\documentclass[10pt,conference]{IEEEtran}

\usepackage[T1]{fontenc}
\usepackage[whole]{bxcjkjatype}

\usepackage{amsmath,amsfonts}
\usepackage{algorithmic}
\usepackage{graphicx}
\usepackage{textcomp}
\usepackage[dvipsnames]{xcolor}
\usepackage{listings}
\usepackage[skins]{tcolorbox}
\usepackage{framed}
\usepackage{xurl}
\usepackage[hidelinks]{hyperref}
\usepackage{cleveref}
\usepackage{xurl}
\usepackage{tabularx}
\usepackage{colortbl}
\usepackage{booktabs}
\usepackage{multirow}
\usepackage{ascmac}
\usepackage{enumitem}
\usepackage{cprotect}
\usepackage{xspace}
\usepackage{tabularx}
\usepackage{booktabs}
\usepackage{mdframed}
\usepackage{fontawesome5}
\usepackage{ragged2e}
\usepackage{pifont}

\crefname{figure}{Figure}{Figure}
\crefname{table}{Table}{Table}
\crefname{section}{Section}{Sections}
\crefname{subsection}{Section}{Sections}

\newcommand{\ReplicationURL}{\url{https://github.com/kusumotolab/quantum-breaking-change-analysis}}

\newtcolorbox{rqbox}{
    colback=gray!10,
    colframe=black,
    boxrule=0.4pt,
    sharp corners
}

{\endMakeFramed}

\definecolor{codebg}{RGB}{242,242,242}
\definecolor{codeline}{RGB}{170,170,170}
\definecolor{codecomment}{RGB}{0,128,0}
\definecolor{codekeyword}{RGB}{0,128,128}
\definecolor{codefunc}{RGB}{52, 148, 186}
\definecolor{codeop}{RGB}{0,128,128}

\lstdefinestyle{qiskitpython}{
    language=Python,
    basicstyle=\linespread{1.08}\ttfamily\footnotesize,
    backgroundcolor=\color{codebg},
    numbers=left,
    numberstyle=\tiny\color{codeline},
    numbersep=6pt,
    xleftmargin=1.2em,
    frame=leftline,
    rulecolor=\color{codeline},
    framesep=4pt,
    columns=fullflexible,
    keepspaces=true,
    showstringspaces=false,
    breaklines=true,
    tabsize=4,
    aboveskip=2pt,
    belowskip=2pt,
    keywordstyle=\color{codekeyword},
    commentstyle=\color{codecomment},
    stringstyle=\color{black},
    emph={execute,transpile,run},
    emphstyle=\color{codefunc},
    morekeywords={from,import},
}

\begin{document}

\title{Understanding API Breaking Changes in \\Quantum Software: From Empirical Analysis\\ to Agentic Migration}
\author{
    \IEEEauthorblockN{
        Haruto Ohto\IEEEauthorrefmark{1},
        Yuta Ishimoto\IEEEauthorrefmark{1},
        Shinji Kusumoto\IEEEauthorrefmark{1}
    }
    \IEEEauthorblockA{
        \IEEEauthorrefmark{1}The University of Osaka, Osaka, Japan\\
        \{hr-ohto, ishimoto, kusumoto\}@ist.osaka-u.ac.jp
    }
}

\maketitle

\begin{abstract}
    Library evolution can introduce breaking changes, requiring client developers to migrate their code.
    For classical software, prior studies have shown that breaking changes are common, and large language model (LLM) agents have been proposed to migrate the affected clients.
    However, it remains unclear whether these findings generalize to quantum software, which is built on libraries such as Qiskit, Cirq, and PennyLane.
    Therefore, we studied the breaking changes of 18 quantum software libraries and evaluated an LLM agent for migration on the clients that these changes affect.
    Our analysis covered 573 release pairs of these libraries, 15{,}228 client repositories, and 22 migrations that developers actually performed in these repositories.
    The results showed that 60.4\% of the release pairs contain at least one breaking change.
    The LLM agent with Claude Sonnet 5.5 produced correct migrations in 64.5\% of the runs.
    In our analysis of the root causes, 14.3\% have quantum-specific causes in circuit compilation and measurement statistics.
    Our findings highlight the prevalence of breaking changes in quantum software libraries. They also suggest that agentic migration requires knowledge of quantum computing as well as information about breaking changes.
\end{abstract}


\section{Introduction}
\label{sec:intro}

Modern software is built on libraries that provide reusable functionality and help reduce development effort~\cite{kula2018ese}.
An application or library that uses another library is its \textit{client}, and the used library is its \textit{dependency}.
Clients access functionality of the library through its application programming interfaces (APIs).
As libraries evolve, new releases provide additional functionality, bug fixes, and security patches~\cite{decan2017saner,decan2019ese}.
To benefit from those improvements, clients need to adopt these releases.

Adopting a new library release can require changes to the client code.
A release may introduce changes that break compatibility with existing client code; such changes are known as \textit{breaking changes}~\cite{jayasuriya2023issta}.
For example, if a library removes a function that a client calls, the client must replace that call to use the new release.
We refer to modifying client code to use a newer version of the same library as \textit{migration}, and to adopting a newer version, including any migration it requires, as \textit{dependency update}.
The effort required for migration can discourage developers from updating.
In fact, 81.5\% of the projects examined in a prior study retained outdated dependencies~\cite{kula2018ese}.
Such update delays can prevent security fixes from reaching dependent projects~\cite{chinthanet2021ese}.

Automating dependency updates could reduce this maintenance burden.
When an update requires migrating client code, developers need to identify the changed APIs and their usages before modifying the affected code.
Existing techniques detect API differences and recommend corresponding code changes~\cite{lamothe2021csur}.
More recently, large language models (LLMs) have been used to generate migrations from API changes and build errors~\cite{reyes2026ese,fruntke2025fse,xia2026fse}.
Agentic approaches let an LLM use tools to inspect code, apply edits, and revise them using build and test feedback~\cite{fruntke2025fse,xia2026fse}.

\textit{Quantum software}, developed to perform computations on quantum computers, is no exception to this reliance on libraries~\cite{stefano2022jss}.
For example, a study of quantum software on GitHub identified 8{,}561 projects using Qiskit, 3{,}338 using Cirq, and 1{,}464 using PennyLane~\cite{upadhyay2025qsw}.
These libraries provide APIs for constructing quantum circuits, simulating their execution, and accessing quantum hardware~\cite{fingerhuth2018plos}.
Updates to these libraries are a practical maintenance concern.
In a survey of 26 quantum software developers, 81\% identified library updates as a source of bugs, making them the most common~\cite{zappin2026tosem}.

For quantum software, understanding the frequency and types of breaking changes and their impact on client code can guide the design of automated update support, as it does for classical (i.e., non-quantum) software~\cite{jayasuriya2023issta,reyes2026ese}.
To this end, we first characterize breaking changes across 18 representative quantum software libraries, comparing 573 release pairs at major and minor version boundaries.
Breaking changes are detected in 60.4\% of these release pairs.
We then analyze references to the changed API elements in 15{,}228 client repositories to estimate their impact.
In 79.8\% of the release pairs with breaking changes, client repositories reference at least one of the changed API elements.
Our results suggest that breaking changes pose a substantial maintenance challenge for quantum software, as they do for classical software.

Building on these findings, we investigate the applicability of agentic migration to quantum software clients.
We reimplemented an agentic approach for migrating JavaScript clients~\cite{xia2026fse}, adapting it to work with Python projects.
The agent first collects the breaking changes of the library from documents such as its release notes, and then locates and edits the client code that uses the changed APIs.
We evaluated the agent on 22 migrations that developers actually performed in these repositories.
We ran the agent with two state-of-the-art models, Claude Sonnet 5.5 and Claude Haiku 5.5.
With Sonnet 5.5, the agent produced correct migrations in 64.5\% of the runs.
Our results suggest that a migration agent for quantum software needs knowledge of quantum computing as well as information about breaking changes.

The contributions of this study are as follows:
\begin{itemize}
    \item An empirical characterization of the frequency and categories of breaking changes across 18 quantum software libraries and 573 release pairs.
    \item An analysis of API references in 15{,}228 client repositories that identifies which breaking changes could affect more clients, helping prioritize the changes that automated update support should address.
    \item An evaluation of an agentic migration approach on 22 migrations of quantum software clients, with an analysis of the root causes of its mistakes that separates quantum-specific causes from classical ones.
\end{itemize}

\textbf{Paper Organization.}
\Cref{sec:related} reviews related work, and \Cref{sec:setup} describes our study design.
\Cref{sec:result} presents the results, followed by a discussion in \Cref{sec:discussion} and threats to validity in \Cref{sec:threats}.
\Cref{sec:conclusion} concludes the paper.

\section{Related Work}
\label{sec:related}

We review the challenges of quantum software evolution and research on breaking changes and migration in classical and quantum software.

\subsection{Challenges of Quantum Software Evolution}
Quantum software is actively developed and maintained.
The number of quantum software repositories was reported to have increased by 200\% and the number of contributors by 150\% between 2017 and 2024~\cite{upadhyay2025qsw}.
In the same study, 1.2 million commits from more than 21{,}000 quantum software repositories were analyzed, with 51.76\% classified as perfective (i.e., improving functionality or performance) and 18.54\% as corrective (i.e., fixing bugs).

For applications that depend on quantum software libraries, rapid library evolution can cause compatibility problems.
In a survey of 26 quantum software developers~\cite{zappin2026tosem}, library updates were the most frequently reported source of bugs, cited by 81\% of respondents.
For researchers studying quantum software, library evolution also poses challenges.
For example, the reproducibility of Bugs4Q, a representative bug dataset for quantum programs~\cite{zhao2023jss}, was shown to decrease from 62.2\% to 16.2\% as the Qiskit version changed from 0.20.1 to 2.3.1~\cite{ohto2026icsme}.
Furthermore, 82.0\% of all reproduction failures were source-related, meaning that restoring reproducibility under the target Qiskit version required changes to client source code, not just version pinning.
To support this migration, we evaluate whether an LLM agent can automatically update client code as quantum software libraries evolve.

\subsection{Breaking Changes in Classical Software}
A breaking change is a change to a library that violates backward compatibility, so that client code written against an earlier release may no longer work~\cite{dig2006jsme,xavier2017saner}.
Such changes are not rare as software ecosystems evolve~\cite{xavier2017saner,raemaekers2017jss}.
For example, in a study of 317 Java libraries, breaking changes accounted for a median of 14.78\% of API changes per library~\cite{xavier2017saner}.
Also, about one third of the releases studied in Maven Central contained at least one breaking change~\cite{raemaekers2017jss}.
Breaking changes can take different forms, such as class removal, method removal, and required parameter addition~\cite{zhang2020saner,du2022issre}.
\Cref{tab:bc_categories} summarizes the categories of breaking changes used in our analysis.

Developers often respond to the risk of breaking changes by postponing updates or reverting to older library versions~\cite{mirhosseini2017ase,kula2018ese,dann2023icse}.
In a study of over 4{,}600 GitHub projects~\cite{kula2018ese}, outdated dependencies persisted in 81.5\% of the projects.
In npm, a JavaScript package ecosystem, maintainers downgrade to avoid defects or incompatibilities and become more conservative in subsequent version selection~\cite{cogo2021tse}.
However, remaining on older versions can prevent clients from benefiting from bug fixes and security patches available in newer releases~\cite{decan2017saner,chinthanet2021ese}.

Dependency-update bots such as Dependabot~\cite{dependabot} and Renovate~\cite{renovate} notify developers of new versions but leave breaking changes for developers to resolve~\cite{fruntke2025fse}.
To identify incompatible APIs directly, APIDiff~\cite{brito2018saner} compares the source code of two Java library versions, AexPy~\cite{du2022issre} compares Python APIs enumerated by importing each release, and another detector compares the abstract syntax trees of two Python releases~\cite{ferdous2026msr}.
On the client side, static analysis can locate usages of the affected APIs~\cite{ochoa2022ese,wang2020fse}.

Beyond detection, existing techniques support dependency updates by recommending or applying the required code changes~\cite{lamothe2021csur,dagenais2011tosem,nguyen2010oopsla,xu2019icpc}.
In a JavaScript evaluation of an LLM agent, supplying fine-grained breaking-change records mined from library repositories raised the build success rate of updated clients from 26.9\% to 92.3\%~\cite{xia2026fse}.
These findings suggest that LLM agents guided by API change information are a promising approach to automated dependency updates.
However, the extent to which these agents can migrate quantum programs to newer library versions remains unclear.

\begin{figure*}[t]
    \centering
    \includegraphics[scale=0.8]{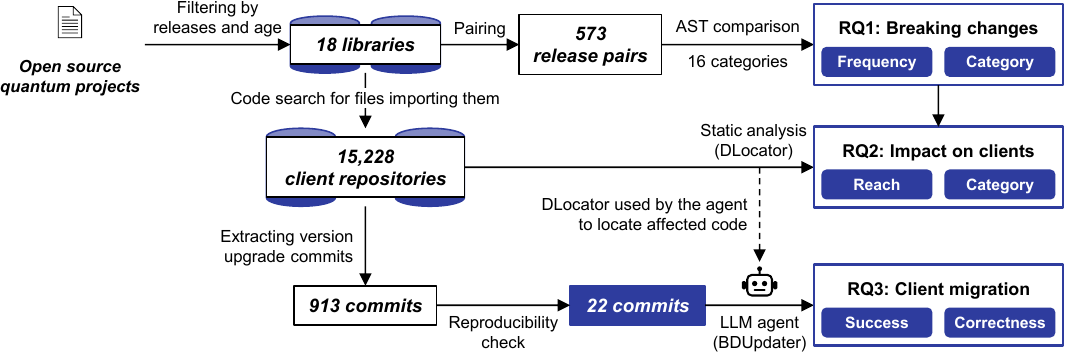}
    \caption{Flow of data collection and analysis for RQ1--RQ3.}
    \label{fig:overview}
\end{figure*}

\subsection{Breaking Changes in Quantum Software}
\label{sec:related_quantum}

Quantum software also faces maintenance challenges related to its domain-specific concepts, as shown by studies of quantum-specific code smells~\cite{chen2023icse} and technical debt~\cite{openja2022jss,ishimoto2024apsec}.
Breaking changes are also a recurring concern in quantum software~\cite{zappin2026tosem}.
For example, code for the Quantum Approximate Optimization Algorithm (QAOA), a representative hybrid quantum-classical algorithm, was updated from Qiskit 1.x to 2.x.
The updated implementation used a default of 10{,}000 shots (i.e., repeated circuit executions with measurement), unlike the previous setting, and produced less accurate results despite equivalent quantum circuits~\cite{cardinal2026qse}.
This example shows that migration must account for changes in sampling behavior to preserve result accuracy.
In addition, a survey of 26 quantum software developers and follow-up interviews with four participants identified demand for tools that automatically detect breaking changes~\cite{zappin2026tosem}.

In quantum software, version pinning can defer migration, but it does not ensure continued maintenance.
Qiskit 1.4 was the last minor release of the 1.x series, and its bug-fix support ended in October 2025 and its security support in June 2026~\cite{qiskit2026roadmap}.
The roadmap~\cite{qiskit2026roadmap} states that an unmaintained version receives no updates and that the recommended action is to upgrade.
IBM shut down the old IBM Quantum Platform, a cloud service for accessing quantum computers, on July 1, 2025.
Continued access required updating connection settings for the new platform, even with pinned library versions~\cite{ibm2025platform}.
Avoiding a library update therefore cannot guarantee continued access to fixes or services, which motivates migration techniques that help clients adopt supported releases.

Quantum software libraries document API removals and their replacements in migration guides~\cite{qiskit2024migration,qiskit2025migration}.
LLM-assisted dependency updates have also been explored for Qiskit, but the evaluation was limited to 25 synthetic snippets and a single pre-1.0 release~\cite{suarez2025chilecon,suarez2026arxiv}.
These efforts do not establish how frequently quantum software libraries introduce breaking changes or how widely the affected APIs are used across client repositories.
To address this gap, we measure both across 18 quantum software libraries and 15{,}228 client repositories and evaluate whether an LLM agent can migrate the affected clients.

\section{Study Design}
\label{sec:setup}

We present our research questions and describe how we select libraries, detect breaking changes, assess their potential impact on clients, and evaluate agentic migration.

\subsection{Research Questions}
\label{sec:rq}

\begin{description}
    \item[RQ1] \textit{How prevalent are breaking changes in the quantum software ecosystem?}
    \item[RQ2] \textit{To what extent do breaking changes potentially affect client repositories?}
    \item[RQ3] \textit{Can an LLM agent migrate client code affected by breaking changes?}
\end{description}

Each row of \Cref{fig:overview} shows the data we collect and analyze for one RQ.
We select 18 quantum software libraries and detect the breaking changes between their releases for RQ1.
For RQ2, we collect client repositories of these libraries and find the ones that reference the API elements removed or modified by these breaking changes.
For RQ3, we mine migration commits made by developers from the client repositories analyzed in RQ2. We use these changes to construct tasks for evaluating an agentic approach to migration.

\subsection{Selecting Quantum Software Libraries}
\label{sec:select_libraries}

\begin{table}
    \caption{Selected libraries, with their release pairs and the client repositories and files that import them.}
    \label{tab:selected_projects}
    \label{tab:rq2_clients}
    \centering
    \small
    \setlength{\tabcolsep}{3pt}
    \begin{tabular}{@{}llrrr@{}}
        \toprule
                           &                                            &          & \multicolumn{2}{c@{}}{Client} \\
        \cmidrule(l){4-5}
        Library            & Category                                   & \#Pairs & \#Repositories & \#Files \\

        \midrule
        Qiskit             & \multirow{4}{*}{Full-stack}        & 34  & 9{,}689  & 113{,}165 \\
        Cirq               &                                    & 20  & 1{,}154  & 42{,}378  \\
        Amazon Braket      &                                    & 125 & 333      & 1{,}141   \\
        Tequila            &                                    & 4   & 43       & 1{,}079   \\
        \midrule
        PennyLane          & \begin{tabular}{@{}l@{}}Full-stack;\\algorithms\end{tabular} & 44 & 2{,}990 & 16{,}001 \\
        \midrule
        Qiskit Aer         & \multirow{5}{*}{Simulators}        & 16  & 5{,}334  & 20{,}106  \\
        DDSIM              &                                    & 25  & 18       & 33        \\
        PyQrack            &                                    & 112 & 18       & 199       \\
        SimulaQron         &                                    & 7   & 43       & 234       \\
        QuTiP              &                                    & 11  & 1{,}632  & 8{,}203   \\
        \midrule
        dimod              & \multirow{4}{*}{Annealing}         & 10  & 913      & 2{,}772   \\
        dwave-system       &                                    & 43  & 687      & 1{,}672   \\
        dwave-cloud-client &                                    & 13  & 89       & 152       \\
        dwave-graphs       &                                    & 4   & 159      & 416       \\
        \midrule
        OpenFermion        & Algorithms                         & 18  & 449      & 2{,}804   \\
        \midrule
        Mitiq              & \multirow{2}{*}{Compilers}         & 49  & 64       & 143       \\
        QMAP               &                                    & 27  & 8        & 8         \\
        \midrule
        qBraid             & Tools                              & 11  & 57       & 169       \\
        \midrule
        Total              &                                    & 573 & 15{,}228 & 172{,}990 \\
        \bottomrule
    \end{tabular}
\end{table}

\begin{table*}[t]
    \caption{Categories of breaking changes and their distributions. Percentages use each column's total. Yellow marks removals of entire API elements in \textit{Breaking}, and green parameter-related changes in the two rightmost columns.}
    \label{tab:bc_categories}
    \centering
    \footnotesize
    \definecolor{rqOneHighlight}{HTML}{FFF176}
    \definecolor{rqTwoHighlight}{HTML}{64D903}
    \setlength{\tabcolsep}{2pt}
    \renewcommand{\arraystretch}{1}
    \begin{tabularx}{\textwidth}{@{}l>{\raggedright\arraybackslash}p{0.25\textwidth}>{\raggedright\arraybackslash}Xrrr}
        \toprule
        Element & Category & Definition & \multicolumn{1}{r}{Breaking} & \multicolumn{1}{r}{\begin{tabular}[c]{@{}r@{}}Breaking\\and reaching\end{tabular}} & \multicolumn{1}{r}{\begin{tabular}[c]{@{}r@{}}(Breaking change,\\client repository) pairs\end{tabular}} \\
        \midrule
        \multirow[t]{2}{*}{Class} & Class Removal~\cite{zhang2020saner} & A public class is removed. & \cellcolor{rqOneHighlight} 2{,}384 (6.8\%) & 942 (9.7\%) & 51{,}357 (4.0\%) \\
         & Base Class Removal~\cite{du2022issre} & A class no longer inherits a base class. & 657 (1.9\%) & 425 (4.4\%) & 54{,}110 (4.2\%) \\
        \midrule
        \multirow[t]{11}{*}{Method} & Method Removal~\cite{zhang2020saner} & A public function or method is removed. & \cellcolor{rqOneHighlight} 4{,}985 (14.1\%) & 961 (9.9\%) & 41{,}029 (3.2\%) \\
         & Required Parameter Addition~\cite{zhang2020saner} & A parameter with no default value is added. & 640 (1.8\%) & \cellcolor{rqTwoHighlight} 210 (2.2\%) & \cellcolor{rqTwoHighlight} 8{,}621 (0.7\%) \\
         & Required Parameter Removal~\cite{zhang2020saner} & A parameter with no default value is removed. & 737 (2.1\%) & \cellcolor{rqTwoHighlight} 273 (2.8\%) & \cellcolor{rqTwoHighlight} 10{,}311 (0.8\%) \\
         & Parameter Reordering~\cite{zhang2020saner} & A parameter's position changes, including when another parameter is inserted or removed. & 1{,}647 (4.7\%) & \cellcolor{rqTwoHighlight} 1{,}015 (10.4\%) & \cellcolor{rqTwoHighlight} 370{,}235 (28.9\%) \\
         & Optional Parameter Addition~\cite{zhang2020saner} & A parameter with a default value is added. & 3{,}440 (9.7\%) & \cellcolor{rqTwoHighlight} 1{,}965 (20.2\%) & \cellcolor{rqTwoHighlight} 339{,}125 (26.5\%) \\
         & Optional Parameter Removal~\cite{zhang2020saner} & A parameter with a default value is removed. & 1{,}791 (5.1\%) & \cellcolor{rqTwoHighlight} 1{,}121 (11.5\%) & \cellcolor{rqTwoHighlight} 181{,}461 (14.2\%) \\
         & Parameter Default Value Addition~\cite{zhang2020saner} & A required parameter becomes optional. & 262 (0.7\%) & \cellcolor{rqTwoHighlight} 122 (1.3\%) & \cellcolor{rqTwoHighlight} 7{,}742 (0.6\%) \\
         & Parameter Default Value Removal~\cite{zhang2020saner} & An optional parameter becomes required. & 116 (0.3\%) & \cellcolor{rqTwoHighlight} 45 (0.5\%) & \cellcolor{rqTwoHighlight} 3{,}721 (0.3\%) \\
         & Parameter Default Value Change~\cite{zhang2020saner} & The default value of a parameter changes. & 897 (2.5\%) & \cellcolor{rqTwoHighlight} 549 (5.6\%) & \cellcolor{rqTwoHighlight} 85{,}216 (6.7\%) \\
         & Var-Positional Removal~\cite{du2022issre} & A \texttt{*args} parameter is removed. & 76 (0.2\%) & \cellcolor{rqTwoHighlight} 41 (0.4\%) & \cellcolor{rqTwoHighlight} 4{,}072 (0.3\%) \\
         & Var-Keyword Removal~\cite{du2022issre} & A \texttt{**kwargs} parameter is removed. & 85 (0.2\%) & \cellcolor{rqTwoHighlight} 44 (0.5\%) & \cellcolor{rqTwoHighlight} 6{,}652 (0.5\%) \\
        \midrule
        \multirow[t]{2}{*}{Field} & Field Removal~\cite{zhang2020saner} & A public attribute or property is removed. & \cellcolor{rqOneHighlight} 3{,}229 (9.1\%) & 244 (2.5\%) & 11{,}442 (0.9\%) \\
         & Attribute Type Change~\cite{du2022issre} & The annotated type of an attribute changes. & 304 (0.9\%) & 47 (0.5\%) & 382 (0.0\%) \\
        \midrule
        Module & Alias Removal~\cite{du2022issre} & A module no longer binds a name it bound. & \cellcolor{rqOneHighlight} 14{,}053 (39.8\%) & 1{,}724 (17.7\%) & 105{,}644 (8.2\%) \\
        \midrule
        \multicolumn{3}{l}{Total} & 35{,}303 (100.0\%) & 9{,}728 (100.0\%) & 1{,}281{,}120 (100.0\%) \\
        \bottomrule
    \end{tabularx}
\end{table*}

To answer the research questions, we selected the libraries from the \textit{List of Open Quantum Projects},\footnote{\url{https://qosf.org/project_list/}} a curated list of open source quantum software projects that accompanies a survey of the field~\cite{fingerhuth2018plos}.
We rely on this list because we aim to study the quantum software ecosystem as a whole.
As a first filtering step, we narrowed the list to libraries that are distributed as Python packages, since Python is the dominant language of quantum software development~\cite{upadhyay2025qsw}.
We then re-applied the criteria of that survey~\cite{fingerhuth2018plos} because some of the listed projects no longer satisfy them (e.g., they are no longer maintained as of June 2026).
Finally, following a prior empirical study of breaking changes~\cite{xavier2017saner}, we discarded the ones in the first quartile of either the number of releases or age, as follows:
\begin{itemize}
    \item \textit{Number of releases.} We selected libraries with more than 18 releases (i.e., the first quartile was 18.5). We applied this criterion to focus on libraries with a substantial release history and to ensure a sufficient number of releases to compare in each library.
    \item \textit{Age.} We selected libraries with more than 2{,}053 days from the first commit (i.e., the first quartile was 2{,}053.75). We applied this criterion to focus on libraries with a sufficient development history for analyzing API changes.
\end{itemize}

Our final selection has 18 libraries, which \Cref{tab:selected_projects} lists.
These 18 libraries span six categories: Quantum full-stack libraries (five libraries), Quantum simulators (five), Quantum annealing (four), Quantum algorithms (two), Quantum compilers (two), and Quantum tools (one).
PennyLane belongs to both the Quantum full-stack libraries and Quantum algorithms categories.
Beyond the criteria above, we excluded one library, dwave-ocean-sdk.
This is a metapackage that ships no source code of its own.

\subsection{Extracting Breaking Changes (RQ1)}
\label{sec:extract_bc}

In this study, we detect the 16 categories of breaking changes listed in \Cref{tab:bc_categories}, taken from prior work~\cite{zhang2020saner,du2022issre}.
We base our classification on the categories defined in a prior static analysis study of Python API evolution~\cite{zhang2020saner}.
We supplement this classification with five additional, statically detectable categories from AexPy~\cite{du2022issre} so that our analysis can cover a broader range of breaking changes.
Our goal is to help client developers identify and address potential incompatibilities before updating a library.
We therefore detect potentially breaking changes, i.e., changes that may break existing client code depending on how clients use the API.
For brevity, we refer to these changes as breaking changes.

To detect breaking changes in quantum software libraries, we extended an existing detector for Python~\cite{ferdous2026msr}.
The extended detector compares the abstract syntax trees of two library releases using entire source files instead of diff hunks.
This change was needed because analyzing only diff hunks sometimes caused the original detector to misclassify code moved within a file as deleted.
Its rules were also adapted to detect breaking changes in the 16 categories listed in \Cref{tab:bc_categories}.
AexPy~\cite{du2022issre}, which enumerates a package's API by importing it, was unsuitable because many older releases of the target libraries cannot be installed on a current version of Python.

We compare only Python source files that implement library functionality, excluding those used for testing, documentation, or packaging.
The detector compares only public API elements because changes to them can affect clients that use the library.
By default, names without a leading underscore are treated as public.
If a module defines \texttt{\_\_all\_\_}, only the names listed in it are treated as public.
Although the detector is not specific to quantum software, the APIs of the selected libraries use standard Python constructs, such as classes, functions, and fields.
\Cref{sec:detection_accuracy} evaluates the validity of the detector for quantum software.

Our unit of analysis is a \textit{release pair}, i.e., a minor or major release and the immediately preceding release.
This gives 573 release pairs, covering nearly a decade from December 2016 to June 2026.
\Cref{tab:selected_projects} reports the number of release pairs.

\subsection{Measuring the Impact of Breaking Changes (RQ2)}
\label{sec:measure_impact}

For RQ2, we collected the client repositories counted in \Cref{tab:rq2_clients} with GitHub REST APIs for code search,\footnote{\url{https://github.com/features/code-search}} following prior empirical studies of quantum software~\cite{stefano2022jss,upadhyay2025qsw}.
A client repository is a GitHub repository with a \texttt{.py} file that imports at least one of the 18 libraries.
For each library, the search covered \texttt{import X} and \texttt{from X} for every namespace \texttt{X} it ships in any of the releases we compare.
Because GitHub code search returns at most 1{,}000 results per query, we split each query into file-size ranges with the \texttt{size:} qualifier and merged the repositories found across the ranges.
For each returned repository, we fetched its head revision and confirmed the imports by parsing its Python files.
Repositories that carry a library instead of using it, such as an installed copy under \texttt{site-packages} or a re-upload of the library's own source, were excluded.
This process yielded 15{,}228 client repositories containing 172{,}990 files that import one of the libraries.

To measure the potential impact of the breaking changes identified in RQ1, we analyzed the source code in the collected client repositories statically.
Static analysis avoids the need to recreate the execution environment of every repository, which is impractical at this scale.
DLocator~\cite{wang2020fse}, a static analysis tool for Python client code, resolves calls to fully qualified names using an alias table derived from import statements.
Because DLocator handles only calls, we extended it to include attribute accesses and names bound by import statements, covering references to fields and re-exported names that breaking changes can remove.
For each breaking change, its potential impact is measured as the number of client repositories that reference the removed or modified API element.
This measure assumes a worst-case scenario in which all such clients upgrade from the earlier to the later release in the pair.

\subsection{Migrating Clients with an LLM Agent (RQ3)}
\label{sec:apply_migration}
To identify migrations performed by developers, we mined the commit histories of the 15{,}228 client repositories analyzed in RQ2.
We found 913 commits across 376 repositories that upgraded library versions declared with \texttt{==} or \texttt{\textasciitilde=}, by tracing version changes in their dependency files (e.g., \texttt{requirements.txt}).
We ran the client of each commit in Docker containers that reproduce the environment of the time.
As a sanity check, we kept the commits whose client code runs with the old library version, fails or changes its output with the new one, and runs with the new one after the developers' fix.
We also checked manually that the developers' fix is a migration to the new library version.
This left 22 commits from 21 client repositories, which we use as migration tasks.
Because 21 of the 22 commits also contain changes unrelated to the migration (i.e., tangled changes~\cite{herzig2013msr}), we retained only the migration-related hunks.
This was done with assistance from an LLM (Claude Opus 5.5).
The LLM separated these hunks from the others and described what each migration-related change does and why it is needed, and the first author reviewed both and revised them as needed.
We use these descriptions in RQ3 to judge whether an agent's migration is semantically equivalent to the developers' fix.

For agentic migration, we applied BDUpdater~\cite{xia2026fse} to these tasks.
The latest version of BDUpdater\footnote{\url{https://github.com/EvanXiaa/BDUpdater}} is provided as an \textit{agent skill}, a package of instructions (e.g., written in \texttt{SKILL.md}) and scripts used by a coding agent such as Claude Code.
BDUpdater works in two stages.
The first stage collects breaking changes from documents (e.g., release notes of a library), checks each change against the library's source code, and converts it into a pattern of the changed API element.
The second stage locates the client code that matches these patterns with a static analysis tool, edits the affected code, and runs validation commands, such as the client's tests.
Because BDUpdater targets JavaScript, we adapted its skill to work with Python projects.
We replaced its JavaScript-specific tools with Python equivalents, including the static analysis tool.
The adapted version also classifies each collected breaking change using the categories in \Cref{tab:bc_categories}.

We ran the adapted skill on Claude Code, using the settings in \Cref{tab:rq3_settings}.
Each stage ran in a new Claude Code session with a prompt that names the skill and lists the inputs of the task.
This enabled Claude Code to explore the repository and modify the code for the migration, following the instructions in the BDUpdater skill.
To perform agentic migration at a reasonable cost, we chose Claude Sonnet 5.5 and Haiku 5.5 as reasonably priced models from the latest Claude generation as of Oct. 2026.\footnote{\url{https://platform.claude.com/docs/en/about-claude/pricing}}
Because LLM outputs vary between runs, we repeated both stages five times for each model.

\begin{table}
    \caption{Claude Code Settings for RQ3.}
    \label{tab:rq3_settings}
    \centering
    \small
    \begin{tabularx}{\columnwidth}{@{}l>{\raggedright\arraybackslash}X@{}}
        \toprule
        Version           & Claude Code 2.1.294 via the Anthropic API, October 15--17, 2026 \\
        Models            & \texttt{claude-sonnet-5-5}, \texttt{claude-haiku-5-5}; default effort and sampling \\
        Prompt            & One zero-shot template per stage for both models, naming the skill ported from BDUpdater \\
        Tools             & Bash, Read, Edit, Write, Glob, Grep; WebFetch, WebSearch, and GitHub in the first stage only \\
        Permissions       & \texttt{dontAsk}; a hook refuses access to our repository and other runs \\
        Limits per run    & 300 turns; 3 h and USD 25 (first stage); 2 h and USD 10 (second stage) \\
        \bottomrule
    \end{tabularx}
\end{table}

\section{Results}
\label{sec:result}

This section reports the results for each of the three RQs.

\subsection{RQ1: Breaking Changes in Quantum Software}
\label{sec:rq1}

To answer RQ1, we measure the frequency and distribution of breaking changes.
We count each detected instance of a category in \Cref{tab:bc_categories} as one \textit{breaking change}; for example, removing the \texttt{QuantumCircuit.bind\_parameters} method counts as one Method Removal.
A release pair containing one or more breaking changes counts as one \textit{breaking pair}.

\begin{figure}
    \centering
    \includegraphics[scale=0.9]{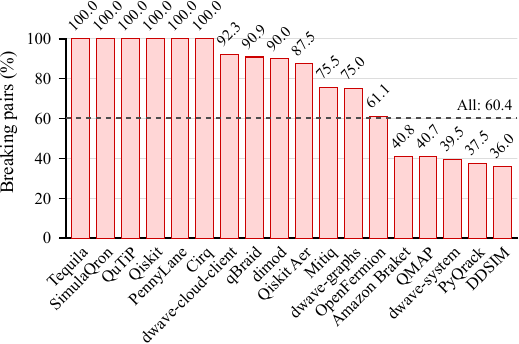}
    \caption{Share of breaking pairs among each library's release pairs, in descending order. The dashed line marks the share over all 573 release pairs.}
    \label{fig:per_library}
\end{figure}

\textbf{Breaking changes are frequent across the quantum software ecosystem (60.4\% of release pairs).}
\Cref{fig:per_library} shows the share of breaking pairs among all analyzed release pairs for each library.
Overall, we detect 35{,}303 breaking changes across 346 of the 573 release pairs (60.4\%).
For the widely used libraries Qiskit, Cirq, and PennyLane~\cite{upadhyay2025qsw}, all analyzed release pairs are breaking pairs.
Users of these libraries should therefore check API compatibility when upgrading.
Even in the library with the lowest share, 36.0\% of the release pairs are breaking pairs.
This suggests that breaking changes are frequently introduced in quantum software libraries as well.

\begin{figure}
    \centering
    \includegraphics[scale=0.9]{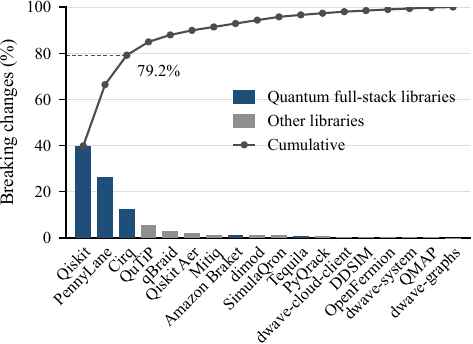}
    \caption{Share of the 35{,}303 breaking changes that each library carries (bars), in descending order, and the cumulative share (line). The dashed line shows the cumulative share of Qiskit, PennyLane, and Cirq.}
    \label{fig:pareto_library}
\end{figure}

\textbf{Qiskit, PennyLane, and Cirq together account for 79.2\% of all detected breaking changes.}
\Cref{fig:pareto_library} shows each library's share of detected breaking changes, along with the cumulative share.
Qiskit alone accounts for 39.9\% of all detected breaking changes, followed by PennyLane (26.5\%) and Cirq (12.8\%).
No other library carries more than 5.8\% of the breaking changes.
Again, these three libraries are widely used in quantum software projects~\cite{upadhyay2025qsw}, suggesting that their breaking changes may affect many clients.

\textbf{Removing an element entirely accounts for 69.8\% of the breaking changes.}
The \textit{Breaking} column in \Cref{tab:bc_categories} reports each category's count and share of all detected breaking changes.
Breaking changes that remove entire API elements (e.g., Class Removal), rather than only parts of those elements (e.g., individual parameters), dominate; their counts and shares are highlighted in yellow in the \textit{Breaking} column of \Cref{tab:bc_categories}.
Besides, the ten parameter-related categories account for 27.5\% of all detected breaking changes.
Most of these breaking changes add or remove an optional parameter.

\begin{figure*}
    \tcbset{difffile/.style={
        enhanced, sharp corners, boxrule=0.4pt, colframe=gray!70, colback=white,
        colbacktitle=gray!20, coltitle=black, fonttitle=\footnotesize\fontfamily{lmtt}\selectfont,
        width=0.9\textwidth, boxsep=0pt, left=0pt, right=0pt, top=0pt, bottom=0pt,
        toptitle=1pt, bottomtitle=1pt, lefttitle=4pt, titlerule=0.4pt, titlerule style=gray!70,
        before skip=0pt, after skip=3pt, center}}
    \newcommand{\diffremoved}[2]{%
        \rowcolor{red!15}
        \makebox[\linewidth][s]{\hspace*{4pt}-\ #1\hfill\textnormal{\textcolor{red!60!black}{\textit{#2}}}\hspace*{4pt}} \\}
    \centering
    \footnotesize\fontfamily{lmtt}\selectfont
    \setlength{\tabcolsep}{0pt}
    \begin{tcolorbox}[difffile, title={\textnormal{\faFile[regular]}\ qiskit/transpiler/passes/optimization/crosstalk\_adaptive\_schedule.py}]
        \begin{tabular}{@{}p{\linewidth}@{}}
            \diffremoved{class CrosstalkAdaptiveSchedule(TransformationPass):}{Class Removal}
            \rowcolor{red!15}
            \hspace*{4pt}-\ \ \ \ \ ... \\
        \end{tabular}
    \end{tcolorbox}
    \begin{tcolorbox}[difffile, title={\textnormal{\faFile[regular]}\ qiskit/transpiler/passes/optimization/\_\_init\_\_.py}]
        \begin{tabular}{@{}p{\linewidth}@{}}
            \diffremoved{from .crosstalk\_adaptive\_schedule import CrosstalkAdaptiveSchedule}{Alias Removal}
            \hspace*{4pt}\phantom{-}\ from .hoare\_opt import HoareOptimizer \\
        \end{tabular}
    \end{tcolorbox}
    \begin{tcolorbox}[difffile, title={\textnormal{\faFile[regular]}\ qiskit/transpiler/passes/\_\_init\_\_.py}]
        \begin{tabular}{@{}p{\linewidth}@{}}
            \diffremoved{from .optimization import CrosstalkAdaptiveSchedule}{Alias Removal}
            \hspace*{4pt}\phantom{-}\ from .optimization import HoareOptimizer \\
        \end{tabular}
    \end{tcolorbox}
    \caption{Three breaking changes by removing the class \texttt{CrosstalkAdaptiveSchedule} in Qiskit 0.46.3--1.0.0. Each block shows one file, with removed lines shaded red and the category assigned by the detector on the right.}
    \label{fig:alias_removal_example}
\end{figure*}

\textbf{An Example from Alias Removal.}
We focus on Alias Removal, the largest category, with 39.8\% of all detected breaking changes.
\Cref{fig:alias_removal_example} shows an example, the removal of the class \texttt{CrosstalkAdaptiveSchedule} in Qiskit 0.46.3--1.0.0.
The class was defined in one module (top), and two packages imported it in their \texttt{\_\_init\_\_.py} (middle and bottom) so that clients could also import it from packages such as \texttt{qiskit.transpiler.passes}.
A name imported this way is a \textit{re-export}.
In this example, both re-exports were removed because the class was deleted.
Therefore, each removed import path can break clients that use it, raising \texttt{ImportError}.

\begin{rqbox}
    \noindent
    \textbf{RQ1:}
    Breaking changes are frequent in quantum software libraries as well; 60.4\% of the release pairs contain at least one breaking change.
    The breaking changes themselves concentrate in three libraries, with Qiskit, PennyLane, and Cirq carrying 79.2\% of all detected breaking changes.
    Removals of entire API elements dominate, accounting for 69.8\% of the detected breaking changes.
\end{rqbox}

\subsection{RQ2: The Potential Impact of Breaking Changes on Client Repositories}
\label{sec:rq2}
To answer RQ2, we examine whether the API elements affected by breaking changes are referenced in client repositories.
A breaking \textit{change} reaches a client repository if the repository references the API element that the change removes or modifies.
A breaking \textit{pair} reaches a client repository if at least one of its breaking changes reaches the repository.

\textbf{Most breaking pairs reach client repositories (79.8\% of breaking pairs).}
Of the 346 breaking pairs identified in RQ1, 276 reach at least one client repository (79.8\%).
This indicates that most release pairs containing breaking changes involve API elements used by clients.
For each library release, client developers should therefore check whether any API elements their code references have changed.

\textbf{Parameter-related changes dominate the breaking changes that reach client repositories (55.4\%).}
The 276 breaking and reaching pairs include 9{,}728 breaking changes that reach at least one client repository.
The \textit{Breaking and reaching} column in \Cref{tab:bc_categories} reports the category distribution of these breaking and reaching changes.
Compared with all detected breaking changes in the \textit{Breaking} column, the share of the ten parameter-related categories increases from 27.5\% to 55.4\%, whereas the share of removals of entire API elements decreases from 69.8\% to 39.8\%.
The counts and shares of parameter-related changes are highlighted in green in the two rightmost columns.
We also count a (breaking change, client repository) pair whenever the change reaches the repository; a change that reaches ten repositories therefore contributes ten pairs.
We identify 1{,}281{,}120 (breaking change, client repository) pairs in total.
Parameter-related changes account for 79.4\% of these pairs, whereas removals of entire API elements account for 16.4\%, indicating that potential client impact is concentrated in parameter-related changes.
These results show that the category distribution of breaking changes that reach client repositories differs from that of all breaking changes detected in RQ1.

\begin{rqbox}
    \noindent
    \textbf{RQ2:}
    79.8\% of the breaking pairs (276 of 346) reach at least one client repository.
    The category distribution also differs: parameter-related changes account for 55.4\% of the breaking changes that reach client repositories, while removals of entire API elements decrease from 69.8\% to 39.8\%.
\end{rqbox}

\subsection{RQ3: Evaluating Agentic Migration}
\label{sec:rq3}

\textbf{Migration Correctness Criteria.}
Following BDUpdater~\cite{xia2026fse}, we first checked whether the migrated code of each agent run passes the \textit{validation commands} of the task with the new library version.
For every task, the validation commands run the client programs affected by the breaking changes to check whether they complete without errors.
They include the client's tests when usable tests are available (16 of the 22 tasks).
Because quantum programs may produce nondeterministic outputs~\cite{zhang2023esem,kaur2025saner}, we executed the validation commands 30 times for the migrated code produced by each agent run, following empirical guidelines~\cite{arcuri2011icse}.
We call an agent run \textit{validated} if all validation commands complete without errors in at least one of these 30 executions.

In addition to checking whether the migrated code ran without errors, we assessed whether the code from each validated run was semantically equivalent to the corresponding developers' fix.
Based on the validation results and this comparison, we classified every run into one of three outcome categories adapted from BDUpdater~\cite{xia2026fse}.
\begin{itemize}
    \item \textit{Not validated.} The migrated code fails the validation commands.
    \item \textit{Incorrect.} The migrated code passes the validation commands but behaves differently from the developers' fix.
    \item \textit{Correct.} The migrated code passes the validation commands and behaves the same as the developers' fix, even if it differs in syntax or uses different APIs.
\end{itemize}

Whether an agent run is validated is determined automatically from the results of the validation commands.
To determine whether a validated agent run is \textit{correct}, we defined correctness criteria for each task from the descriptions of what each change in the developers' fix does and why it is needed.
We then developed dedicated scripts that automatically check the migrated code against these criteria by executing it and comparing the results.
Because the scripts automatically apply the predefined criteria, the classification itself involves no subjective judgment.

\textbf{Evaluation Metrics.}
We measured \textit{pass@5}~\cite{chen2021arxiv} and \textit{pass\^{}5}~\cite{yao2024iclr} separately for validation and correctness.
For each criterion, pass@5 is the share of tasks in which at least one of the five agent runs meets the criterion, whereas pass\^{}5 is the share in which all five runs meet it.
Finally, we recorded the API cost (USD) and elapsed time (minutes) for each agent run.
The cost was calculated from token usage and the model's per-token prices.
Elapsed time covered the entire Claude Code session, including the agent's tool calls.

\begin{table}[t]
    \caption{Outcomes of the 110 agent runs per model, with counts in parentheses.}
    \label{tab:rq3_outcomes}
    \centering
    \small
    \scalebox{0.95}{%
        \begin{tabular}{@{}lrrr@{}}
            \toprule
            Model      & Not validated & Incorrect    & Correct      \\
            \midrule
            Sonnet 5.5 & 1.8\% (2)     & 33.6\% (37)  & 64.5\% (71)  \\
            Haiku 5.5  & 42.7\% (47)   & 17.3\% (19)  & 40.0\% (44)  \\
            \bottomrule
        \end{tabular}%
    }
\end{table}

\begin{table}[t]
    \caption{Migration results of each model. Both metrics are calculated over the 22 tasks.}
    \label{tab:rq3_results}
    \centering
    \begin{tabular}{@{}llrr@{}}
        \toprule
        Criteria  & Measure       & Sonnet 5.5         & Haiku 5.5          \\
        \midrule
        Validated & pass@5        & 100.0\% (22)       & 86.4\% (19)        \\
                  & pass\^{}5     & 95.5\% (21)        & 31.8\% (7)         \\
        \midrule
        Correct   & pass@5        & 77.3\% (17) & 63.6\% (14) \\
                  & pass\^{}5     & 50.0\% (11) & 18.2\% (4)  \\
        \bottomrule
    \end{tabular}
\end{table}

\textbf{Results.}
\Cref{tab:rq3_outcomes} shows the distribution of the three outcomes for each model.
\Cref{tab:rq3_results} reports pass-rate metrics for validated and correct runs.
\Cref{tab:rq3_cost} reports combined API cost and session time across both stages for each model.

\textbf{From \Cref{tab:rq3_outcomes}, about one third of validated runs do not meet the correctness criteria.}
Of the 110 agent runs, 108 (98.2\%) are validated with Sonnet 5.5 and 63 (57.3\%) with Haiku 5.5.
In terms of correctness, only 71 (64.5\%) of the Sonnet runs and 44 (40.0\%) of the Haiku runs are correct.
This indicates that passing validation alone is insufficient as a criterion for determining whether a migration is correct (i.e., semantically equivalent to the corresponding developers' fix).

\Cref{fig:rq3_migration_example} shows a correct migration of Qoin, a client application that generates random numbers with a quantum circuit.
After Qiskit 1.0.0 removed \texttt{execute}, the developers replaced it with \texttt{BackendSampler}~\cite{ace072024qoin}, while the agent used \texttt{transpile} and \texttt{backend.run}.
Despite using different APIs, both implementations measure the circuit once and read the result as a random integer.

\begin{figure}
    \tcbset{diffside/.style={
        enhanced, sharp corners, boxrule=0.4pt, colframe=gray!70, colback=white,
        colbacktitle=gray!20, coltitle=black, fonttitle=\small\rmfamily,
        width=\linewidth, boxsep=0pt, left=0pt, right=0pt, top=0pt, bottom=0pt,
        toptitle=1pt, bottomtitle=1pt, lefttitle=4pt, titlerule=0.4pt, titlerule style=gray!70,
        before skip=0pt, after skip=3pt}}
    \newcommand{\diffgutter}[2]{\hspace*{2pt}\textcolor{gray}{\makebox[1.6em][r]{#1}\hspace{0.5em}\makebox[1.6em][r]{#2}}\hspace*{2pt}}
    \newcommand{\diffdel}[2]{\rowcolor{red!15}\diffgutter{#1}{}-\ #2 \\}
    \newcommand{\diffadd}[2]{\rowcolor{green!15}\diffgutter{}{#1}+\ #2 \\}
    \newcommand{\diffaddcont}[1]{\rowcolor{green!15}\diffgutter{}{}\phantom{+}\ #1 \\}
    \newcommand{\diffctx}[3]{\diffgutter{#1}{#2}\phantom{-}\ #3 \\}
    \newcommand{\diffskip}{\diffgutter{}{}\phantom{-}\ \textcolor{gray}{...} \\}
    \centering
    \scriptsize\fontfamily{lmtt}\selectfont
    \setlength{\tabcolsep}{0pt}
    \begin{tcolorbox}[diffside, title={\faUser[regular]\ Developers' fix~\cite{ace072024qoin}}]
        \begin{tabular}{@{}p{\linewidth}@{}}
            \diffdel{34}{self.\_backend = AerSimulator()}
            \diffadd{37}{self.\_backend = BackendSampler(AerSimulator())}
            \diffskip
            \diffctx{63}{66}{circuit = QuantumCircuit(num\_qubits, num\_qubits)}
            \diffctx{66}{69}{circuit.h(range(num\_qubits))}
            \diffctx{69}{72}{circuit.measure(range(num\_qubits), range(num\_qubits))}
            \diffdel{72}{counts = execute(circuit,}
            \diffdel{73}{\phantom{counts = execute(}self.\_backend,}
            \diffdel{74}{\phantom{counts = execute(}shots=1).result().get\_counts()}
            \diffadd{75}{result = self.\_backend.run(circuit, shots=1).result()}
            \diffadd{78}{quasi\_dist = result.quasi\_dists[0]}
            \diffadd{81}{counts = \{bin(k)[2:].zfill(num\_qubits): int(v * 1)}
            \diffaddcont{\phantom{counts = \{}for k, v in quasi\_dist.items()\}}
            \diffadd{84}{counts = dict(sorted(counts.items()))}
        \end{tabular}
    \end{tcolorbox}
    \begin{tcolorbox}[diffside, title={\faRobot\ Agent's migration (Sonnet 5.5)}]
        \begin{tabular}{@{}p{\linewidth}@{}}
            \diffctx{63}{63}{circuit = QuantumCircuit(num\_qubits, num\_qubits)}
            \diffctx{66}{66}{circuit.h(range(num\_qubits))}
            \diffctx{69}{69}{circuit.measure(range(num\_qubits), range(num\_qubits))}
            \diffdel{72}{counts = execute(circuit,}
            \diffdel{73}{\phantom{counts = execute(}self.\_backend,}
            \diffdel{74}{\phantom{counts = execute(}shots=1).result().get\_counts()}
            \diffadd{72}{new\_circuit = transpile(circuit, self.\_backend)}
            \diffadd{73}{counts = self.\_backend.run(new\_circuit,}
            \diffadd{74}{\phantom{counts = self.\_backend.run(}shots=1).result().get\_counts()}
        \end{tabular}
    \end{tcolorbox}
    \caption{Migration of Qoin after Qiskit 1.0.0 removed \texttt{execute}, showing only the lines that replace \texttt{execute} and the circuit before them.}
    \label{fig:rq3_migration_example}
\end{figure}

\textbf{All five agent runs are correct for only 50.0\% of tasks with Sonnet 5.5 and 18.2\% with Haiku 5.5.}
For correctness, Sonnet 5.5 has a \textit{pass@5} of 77.3\% (17 of 22 tasks), compared with 63.6\% (14 tasks) for Haiku 5.5.
On the other hand, all five agent runs are correct for only 50.0\% of the tasks (11 tasks) with Sonnet and 18.2\% (4 tasks) with Haiku, as measured by \textit{pass\^{}5}.
These results suggest that multiple agent runs may be needed to obtain a correct migration.

\begin{table}[t]
    \caption{Mean cost and time per agent run.}
    \label{tab:rq3_cost}
    \centering
    \setlength{\tabcolsep}{4pt}
    \begin{tabular}{@{}lrr@{}}
        \toprule
        Model      & Cost (USD) & Time (min) \\
        \midrule
        Sonnet 5.5 & 1.79       & 9.3        \\
        Haiku 5.5  & 0.98       & 17.0       \\
        \bottomrule
    \end{tabular}
\end{table}

\textbf{Haiku 5.5 has a lower API cost per run than Sonnet 5.5 but requires more session time.}
\Cref{tab:rq3_cost} combines both stages by summing the rounded stage-specific values.
No run reached the time, cost, or turn limits specified in \Cref{tab:rq3_settings}.
The sums of the stage-specific means are USD 1.79 and 9.3 minutes with Sonnet 5.5, compared with USD 0.98 and 17.0 minutes with Haiku 5.5.
Sonnet 5.5's higher rate of correct migrations is consistent with its stronger reported performance on agentic coding tasks compared with Haiku 5.5.\footnote{\url{https://www.anthropic.com/claude-haiku-5-5}}
Choosing between these models therefore involves a trade-off: Sonnet 5.5 offers a higher rate of correct migrations and shorter sessions at a higher API cost per run.

\begin{rqbox}
    \noindent
    \textbf{RQ3:}
    The agent passes the validation commands in 98.2\% of the runs with Sonnet 5.5 and 57.3\% with Haiku 5.5, but about a third of these validated runs behave differently from the developers' fix, i.e., incorrect migrations.
    Haiku 5.5 has a lower API cost per run but requires more session time than Sonnet 5.5.
\end{rqbox}

\section{Discussion}
\label{sec:discussion}

\subsection{Validity of the Breaking Change Detector}
\label{sec:detection_accuracy}

In RQ1, we applied a breaking-change detector developed for general Python libraries~\cite{ferdous2026msr}.
This section discusses the validity of applying this detector to quantum software libraries.
To assess this validity, we examined false positives and false negatives of the detector.

To check for false positives, we initially sampled 96 of the 35{,}303 detected breaking changes, with the sample size calculated for a 95\% confidence level and a target margin of error of $\pm 10$ percentage points ($p=0.5$, with finite-population correction).
To ensure coverage of all 18 libraries, we randomly sampled one additional change from each of the five libraries absent from the initial sample, yielding 101 changes in total.
Two of the authors independently checked whether each sampled change reported by the detector was an actual breaking change by examining the source code of both releases.
Their agreement was \textit{almost perfect}~\cite{viera2005fammed}, with a Fleiss's kappa~\cite{fleiss1971apa} of 0.92.
The two authors then resolved the one disagreement through discussion.
As a result, the detector has a precision of 94.1\% (95\% Wilson confidence interval 87.6--97.2\%), suggesting that most sampled detections are genuine breaking changes.

\begin{table*}[t]
    \caption{Root causes for runs that did not produce a correct migration. Categories marked with $\dagger$ also appear among the failures and limitations reported for BDUpdater~\cite{xia2026fse}, and the \#Validated column counts the validated runs in each category.}
    \label{tab:rq3_causes}
    \centering
    \small
    \scalebox{0.85}{%
        \begin{tabularx}{1.176\textwidth}{lrrrrrX}
            \toprule
                                                          &             & \multicolumn{3}{c}{\#Runs} &             &                                                                    \\
            \cmidrule(lr){3-5}
            Root cause                                    & \#Tasks     & Sonnet                     & Haiku       & Sum                  & \#Validated & Definition                                                         \\
            \midrule
            \textbf{Quantum-specific}                     & \textbf{4}  & \textbf{9}                 & \textbf{6}  & \textbf{15 (14.3\%)} & \textbf{15} & Fixing the mistake requires knowledge of quantum computing.        \\
            \quad Circuit compilation                     & 3           & 4                          & 1           & 5 (4.8\%)            & 5           & How circuits are placed, routed, and synthesized for a device.     \\
            \quad Measurement statistics                  & 1           & 5                          & 5           & 10 (9.5\%)           & 10          & How the number of shots determines the sampling error.             \\
            \midrule
            \textbf{Classical}                            & \textbf{18} & \textbf{30}                & \textbf{60} & \textbf{90 (85.7\%)} & \textbf{41} & Any mistake that is not quantum-specific.                          \\
            \quad Not explicitly documented$^\dagger$     & 12          & 10                         & 40          & 50 (47.6\%)          & 12          & The change or how to adapt to it is not explicitly documented.     \\
            \quad Overlooked documented changes$^\dagger$ & 6           & 10                         & 13          & 23 (21.9\%)          & 19          & The first stage overlooks a documented change.                     \\
            \quad Semantics misunderstanding$^\dagger$    & 3           & 8                          & 0           & 8 (7.6\%)            & 8           & The second stage misreads the client code or the API.              \\
            \quad Indirectly affected test code$^\dagger$ & 1           & 2                          & 5           & 7 (6.7\%)            & 0           & A client test fails for reasons unrelated to the migrated library. \\
            \quad Package not in the container            & 1           & 0                          & 2           & 2 (1.9\%)            & 2           & The replacement needs a package that the container lacks.          \\
            \midrule
            Total                                         & 19          & 39                         & 66          & 105 (100.0\%)        & 56          &                                                                    \\
            \bottomrule
        \end{tabularx}%
    }
\end{table*}

As for false negatives, because no comprehensive ground-truth dataset of breaking changes is available for the release pairs under study, we used the changes reported by AexPy~\cite{du2022issre}, another breaking-change detection tool, as a reference.
From the release pairs that AexPy can analyze, we randomly selected 50 pairs, which include 1{,}161 breaking changes reported by AexPy.
Our detector finds 1{,}007 of these breaking changes, yielding a recall of 86.7\% (95\% confidence interval 73.8--90.1\%, bootstrapped over the release pairs).
Although the detector identifies most changes reported by AexPy, it still misses some.

\subsection{Failure Analysis for Agentic Migration}
\label{sec:incorrect_migrations}

To better understand the limitations of the agentic migration approach for quantum software and identify opportunities for improvement, we analyzed the root causes of mistakes made by the agent.
Two of the authors independently examined the results of every agent run that did not produce a correct migration and classified the root causes as shown in \Cref{tab:rq3_causes}.
We divided the root causes into quantum-specific and classical causes, applying the definition of quantum-specific bugs~\cite{paltenghi2022oopsla} to mistakes made by the agent: it is quantum-specific if fixing it requires knowledge of quantum computing, and classical otherwise.
We based classical categories on those in BDUpdater~\cite{xia2026fse} and quantum-specific ones on the quantum computing knowledge the agent lacked.
Their agreement was \textit{almost perfect}~\cite{viera2005fammed}, with a Fleiss's kappa~\cite{fleiss1971apa} of 0.82.
They resolved disagreements through discussion.

Of the runs that did not produce a correct migration, 90 runs (85.7\%) have classical causes.
These classical causes even include runs on breaking changes to the APIs for quantum circuits or their execution.
For example, Qiskit 2.0.0 rejects a custom coupling map for a backend with gates on three or more qubits, but in 7 of the 10 runs on one task, the first stage did not collect this change, even though other runs of the first stage collected it, so the agent left the call unchanged.
These mistakes lie in collecting the change rather than in knowledge of quantum computing.
Therefore, improvements to BDUpdater, such as more complete mining of breaking changes, could also help migrate quantum software.

Quantum-specific causes account for the remaining 15 runs (14.3\%).
In all these runs, the first stage was able to capture the relevant breaking change, but the second stage was not able to preserve the behavior.
In 4 runs, the second stage judged that the change does not affect the client or did not find where it applies.
In the other 11 runs, it replaced the changed API with one that behaves differently.
These failures arose because the agent did not understand how the API changes affected the client circuits or measurements, or how to preserve their behavior during migration.
Thus, these failures stem from a lack of quantum computing knowledge.
All these runs passed the validation commands, but 14 produced different outputs without errors, as quantum-specific bugs tend to do~\cite{paltenghi2022oopsla}.

\begin{figure}
    \tcbset{diffside/.style={
        enhanced, sharp corners, boxrule=0.4pt, colframe=gray!70, colback=white,
        colbacktitle=gray!20, coltitle=black, fonttitle=\small\rmfamily,
        width=\linewidth, boxsep=0pt, left=0pt, right=0pt, top=0pt, bottom=0pt,
        toptitle=1pt, bottomtitle=1pt, lefttitle=4pt, titlerule=0.4pt, titlerule style=gray!70,
        before skip=0pt, after skip=3pt}}
    \newcommand{\diffgutter}[2]{\hspace*{2pt}\textcolor{gray}{\makebox[1.6em][r]{#1}\hspace{0.5em}\makebox[1.6em][r]{#2}}\hspace*{2pt}}
    \newcommand{\diffdel}[2]{\rowcolor{red!15}\diffgutter{#1}{}-\ #2 \\}
    \newcommand{\diffadd}[2]{\rowcolor{green!15}\diffgutter{}{#1}+\ #2 \\}
    \newcommand{\diffctx}[3]{\diffgutter{#1}{#2}\phantom{-}\ #3 \\}
    \newcommand{\diffskip}{\diffgutter{}{}\phantom{-}\ \textcolor{gray}{...} \\}
    \newcommand{\ind}{\phantom{xxxx}}
    \newcommand{\q}{\textquotesingle}
    \centering
    \scriptsize\fontfamily{lmtt}\selectfont
    \setlength{\tabcolsep}{0pt}
    \begin{tcolorbox}[diffside, title={\faUser[regular]\ Developers' fix~\cite{machin2026qiskit}}]
        \begin{tabular}{@{}p{\linewidth}@{}}
            \diffctx{131}{146}{pass\_manager\_config.unitary\_synthesis\_plugin\_config = \{}
            \diffdel{132}{\ind \q basic\_approximations\q: approximations,}
            \diffdel{133}{\ind \q basis\_gates\q: discrete\_basis\_gates,}
            \diffadd{147}{\ind \q depth\q: 5,}
            \diffadd{148}{\ind \q recursion\_degree\q: 3,}
            \diffskip
            \diffctx{135}{150}{\}}
        \end{tabular}
    \end{tcolorbox}
    \begin{tcolorbox}[diffside, title={\faRobot\ Agent's migration (Sonnet 5.5)}]
        \begin{tabular}{@{}p{\linewidth}@{}}
            \diffctx{131}{107}{pass\_manager\_config.unitary\_synthesis\_plugin\_config = \{}
            \diffdel{132}{\ind \q basic\_approximations\q: approximations,}
            \diffdel{133}{\ind \q basis\_gates\q: discrete\_basis\_gates,}
            \diffadd{108}{\ind \q depth\q: 5,}
            \diffskip
            \diffctx{135}{110}{\}}
        \end{tabular}
    \end{tcolorbox}
    \caption{Migration of the Solovay--Kitaev synthesis of a client to Qiskit 2.5.2. Qiskit 2.1.0 changed the default recursion degree from 3 to 5.}
    \label{fig:sk_example}
\end{figure}

For example, in the circuit compilation category, the agent does not see how a change alters the compiled circuit, as \Cref{fig:sk_example} shows one of the 5 runs with this cause.
The client synthesizes rotations with the Solovay--Kitaev algorithm~\cite{dawson2006qic}, whose default recursion degree Qiskit 2.1.0 changed from 3 to 5.
To preserve the existing behavior, the developers explicitly set \texttt{recursion\_degree} to 3~\cite{machin2026qiskit}, whereas the agent did not add this setting, which means that the new default of 5 was used.
With the new default, the migrated code approximates a sample rotation with half the error but with 2{,}749 gates instead of 99, indicating that the migration fails to preserve the intended balance between approximation accuracy and circuit size.
Thus, judging whether the change affects the client code requires knowing that the recursion degree trades approximation precision against the number of gates.

\subsection{Code Quality Beyond Correctness}
\label{sec:migration_quality}

A correct migration may still introduce extensive changes or make the code harder to maintain.
We therefore compared correct agent runs with developer fixes in terms of change size, code complexity, and maintainability.
For each model, we included only tasks with at least one correct run (17 tasks for Sonnet 5.5 and 14 for Haiku 5.5).

Specifically, we measured (1) the number of changed lines of code, (2) the change in cyclomatic complexity (CC)~\cite{mccabe1976tse}, and (3) the change in the maintainability index (MI)~\cite{coleman1994computer}.
For both correct agent runs and developer fixes, we computed these metrics from the differences between the client code before and after migration.
We used Radon\footnote{\url{https://radon.readthedocs.io/}} to compute CC and MI.
For each of these tasks, we computed the minimum, median, and maximum of each metric across the correct runs.
\Cref{tab:rq3_quality_by_model} shows the medians of these values across the tasks and the median of the developer fixes (Dev.) across the same tasks.
We compared these values with the developer fixes using the Wilcoxon signed-rank test~\cite{wilcoxon1945bb} with Holm correction~\cite{holm1979sjs} over the nine tests of each model.
We also counted source locations in the changed lines that produced new deprecation warnings during reruns.

For both models, correct agent migrations showed no statistically significant differences from developer fixes in any of the three code metrics.
All Holm-corrected $p$-values were at least 0.67, including comparisons using the per-task maxima.
In addition, only 1 of the 115 correct runs added a call to a deprecated API, and so did the developer fix in 1 of the 17 tasks.
These results suggest little change in code complexity and maintainability after correct agentic migrations.

\begin{table}[t]
    \caption{Code quality of correct migrations by model (medians across tasks).
        CC: cyclomatic complexity; MI: maintainability index.}
    \label{tab:rq3_quality_by_model}
    \centering
    \small
    \setlength{\tabcolsep}{2pt}
    \begin{tabular}{@{}lrrrr@{\hspace{8pt}}rrrr@{}}
        \toprule
                      & \multicolumn{4}{c}{Sonnet 5.5 (17 tasks)} & \multicolumn{4}{c}{Haiku 5.5 (14 tasks)}                                     \\
        \cmidrule(lr){2-5} \cmidrule(l){6-9}
        Measure       & Dev.                                      & Min     & Med. & Max  & Dev. & Min     & Med.    & Max  \\
        \midrule
        \#Changed lines & 15.0                                      & 12.0    & 14.5 & 18.0 & 10.0 & 9.5     & 13.5    & 16.0 \\
        $\Delta$CC    & 0                                         & 0       & 0    & 0    & 0    & 0       & 0       & 0    \\
        $\Delta$MI    & 0.00                                      & $-$0.01 & 0.00 & 0.01 & 0.00 & $-$0.02 & $-$0.01 & 0.03 \\
        \bottomrule
    \end{tabular}
\end{table}

\subsection{Implications}
\label{sec:implications}

\textbf{Prioritize migration support by client usage.}
Removals dominate detected breaking changes in RQ1 (69.8\%), but parameter-related changes dominate those that reach clients in RQ2 (55.4\%).
Therefore, library maintainers should prioritize migration guidance for parameter-related changes, which account for most breaking changes that reach clients.

\textbf{Improve documentation and change collection.}
In RQ3, failures arose when documentation did not explicitly describe changes or adaptation steps, or when the agent overlooked documented changes (73 runs from \Cref{tab:rq3_causes}).
Library maintainers should explain which client code needs updating and provide before-and-after code examples for each breaking change.
Also, automated migration tools should iteratively check for documented breaking changes missing from their collected lists before editing client code.

\textbf{Develop quantum-specific migration support.}
The quantum-specific failures occurred even though the agent had collected the relevant change (\Cref{sec:incorrect_migrations}).
These cases motivate extending general migration techniques with quantum-specific support for reasoning about circuit size, approximation accuracy, and measurement statistics.
A concrete direction is to equip agents with tools or skills for executing quantum circuits and comparing circuit size and measurement statistics before and after migration.

\section{Threats to Validity}
\label{sec:threats}

\textbf{Construct Validity.}
Some detected breaking changes, such as Optional Parameter Addition and Parameter Reordering, may preserve backward compatibility, depending on how clients use the API.
Therefore, our approach may overestimate the number of backward-incompatible changes.
However, excluding these categories would overlook potential incompatibilities, as inserting or reordering parameters can cause positional arguments in existing calls to bind to different parameters.
In RQ2, we did not perform dynamic analysis to validate the impact of breaking changes on clients.
In addition, a client repository that references a removed or modified API element does not necessarily use the corresponding library releases, so the reach may include false positives.
Therefore, the reported reach indicates potential impact rather than confirmed failures or behavioral changes.
However, in RQ3, we executed client code for 22 migration tasks and confirmed failures or behavioral changes after the library updates.
This provides evidence of actual impact in these selected cases, although it does not validate reach across all clients analyzed in RQ2.

\textbf{Internal Validity.}
To prevent the agent from retrieving the developers' fixes, the second stage had neither the web tools nor access to GitHub.
However, the fixes are public and may be in the models' training data.
In the three Qiskit 2.x tasks whose fixes were committed after the training data cutoff of both models (June 2026), only 3 of the 30 runs are correct, compared with 15 of 40 in the other Qiskit 2.x tasks. %
Although task difficulty may also explain this gap, our results may overestimate how well the agent migrates clients whose fixes are not in its training data.
Our goal is to characterize the performance of an existing agentic migration approach on selected quantum software migrations.
We therefore interpret our findings as performance on these selected tasks; generalization to migrations absent from model training remains future work.
Because every run used the adapted BDUpdater skill, we did not separate the contribution of the skill from the capabilities of the models.
An ablation against a baseline without the skill remains future work.

\textbf{External Validity.}
Our experiments are limited to quantum software written in Python, which is the dominant language for quantum software~\cite{upadhyay2025qsw}.
The 22 tasks used in RQ3 concentrate on Qiskit (17 tasks), so the results mainly reflect its clients.
These tasks represent migrations actually performed by developers, and Qiskit has the most client repositories in our data, making it a practically relevant setting for this evaluation.
We evaluated our agentic approach only with models from the Claude family, and its performance with other model families (e.g., GPT) remains to be investigated.

\section{Conclusion}
\label{sec:conclusion}
To understand breaking changes in quantum software, we investigated their prevalence in 18 quantum software libraries and potential impact on 15{,}228 client    repositories.
We then evaluated whether an LLM agent could migrate the affected clients correctly.
In RQ1, we showed that 60.4\% of the release pairs contain at least one breaking change.
In RQ2, we showed that 79.8\% of the breaking pairs reach at least one client repository. Parameter-related changes account for 55.4\% of the breaking changes that reach clients.
With Sonnet 5.5, BDUpdater ported to Python produced correct migrations in 64.5\% of the runs on 22 migrations that developers performed.
Across both models, about a third of the runs that passed the validation commands still behaved differently from the developers' fix.
Most runs that did not produce a correct migration across both models have classical causes.
On the other hand, 14.3\% have quantum-specific causes, which arise even though the agent knows what has changed.
Our investigation suggests that migrating quantum software requires knowledge of quantum computing as well as information about breaking changes.
These findings open an avenue for research on migration agents that use quantum-specific tools to execute circuits and compare their behavior before and after migration.

\section{Data Availability}
Our tools, data, and instructions to reproduce the results are available at \ReplicationURL.

\section*{Acknowledgments}
This research was partially supported by JSPS KAKENHI Japan (Grant Number: JP25K15056, JP26H02500, and JP26K25555).

\bibliographystyle{IEEEtran}
\bibliography{reference}

\end{document}